\documentclass{aa}  
\usepackage{graphicx} 
\usepackage{subfig}   

\usepackage{tabularx}

\usepackage{txfonts}
\usepackage{hyperref} 
\hypersetup{
    colorlinks=true,
    filecolor=magenta,      
    urlcolor=cyan,
    pdftitle={Sharelatex Example},
    citecolor=blue, 
}
\usepackage{xcolor}

\newcommand{\FIG}[1]{{Fig.~}}
\newcommand{\EQ}[1]{{Eq.~}}
\newcommand{\SECT}[1]{{Sect.~}}

\usepackage[normalem]{ulem}

\begin{document} 

\title{
Experimental Validation of High-Order Dithering for Improved Post-Processing in Space-Based Coronagraphic Observations
}

   \author{A. Lau
           \inst{1}
           \and
           \'{E}. Choquet \inst{1}
           \and
           L. Altinier \inst{1}
           \and
           R. Pourcelot \inst{2, 3}
           \and
           I. Laginja \inst{4, 5}
           \and 
           S. Steiger \inst{2}
           \and
           A. Vigan \inst{1}
          \and
           R. Soummer \inst{2}
           }
           
   \institute{Aix Marseille Univ, CNRS, CNES, LAM, Marseille, France\\
               \email{alexis.lau@lam.fr}
            \and
                Space Telescope Science Institute, 3700 San Martin Drive, Baltimore, MD 21218, USA
            \and 
                Max Planck Institute for Astronomy, D-69117 Königstuhl 17, Heidelberg, Germany
            \and
                LIRA, Observatoire de Paris, Université PSL, Sorbonne Université, Université Paris Cité, CY Cergy Paris Université, 92190 Meudon, France
            \and
                NOVA/Leiden University, Einsteinweg 55, 2333 CC Leiden, The Netherlands
             }
\date{}
\abstract
{The Roman Space Telescope Coronagraphic Instrument (Roman CGI) will be the first mission to demonstrate high-contrast imaging technologies in space, enabling the characterisation of exoplanets in reflected light. It aims to achieve contrast limits of \(10^{-7}\) or better at separations of 6–9~\(\lambda / D\) with active wavefront control. The ultimate detection limits of CGI are expected to be constrained by temporal wavefront variations between science targets and reference-star observations, which introduce residual errors for reference differential imaging (RDI) and related post-processing techniques.}
{We aim to improve the empirical modelling of the stellar point-spread function (PSF) for post-processing by introducing controlled phase variations expressed in a modal basis and implemented as deformable-mirror (DM) dithers during reference star observations, a method termed high-order dithering (HOD). By measuring how these mode-based perturbations affect the coronagraphic PSF, we test whether the reference library enables more effective subtraction of residual starlight and improves detection limits.}
{We conduct experiments on the HiCAT high-contrast imaging testbed, designed for system level technology development for future space missions.  Reference libraries were constructed from single-mode Zernike dithers over the full modal set, subsets grouped by radial degree and linear combinations within a simulated observing sequence representative of Roman CGI operations. Their impact was assessed through throughput-corrected \(5\sigma\) detection limits expressed in contrast units. This work presents the first experimental demonstration of the high-order dithering approach.}
{High-order dithering improves the post-processed contrast with gains depending on modal family and dither amplitude. In our study, the strongest gains are obtained mainly beyond \(5\,\lambda/D\). Full-modal-set single-mode libraries yield mean gains across the dark zone (DZ) of 1.5--3.0, with a peak gain of up to 5 at large separations, relative to the standard undithered sequence. Among the radial-group libraries, the extended linear-combination library yields the highest observed peak gain of 2.5 at \(7\)--\(8\,\lambda/D\), corresponding to approximately 1 mag deeper detection limits.}
{Our results demonstrate that high-order dithering during reference star acquisition can enrich the empirical speckle model used for post-processing and improve RDI performance in the tested HiCAT sequences under Roman-like conditions. The HiCAT experiments provide a proof of concept for HOD, but dedicated Roman simulations are needed to design and evaluate Roman-specific observing strategy, including the choice of dither states, their amplitudes, and the allocation of reference time across them.}

\titlerunning{Testbed validation of High-Order Dithers}
\maketitle
\section{Introduction} 
Thousands of exoplanets have been discovered using indirect techniques, notably radial velocity and transit photometry. Although these methods have enabled statistical studies of planetary populations, the characterisation of Earth-like planets orbiting Sun-like stars remains a major observational challenge. To do this, direct imaging is necessary to observe the light reflected or emitted by a sizeable sample of these planets and to access their atmospheric properties through photometry and spectroscopy. However, such observations are limited by the small planet-star angular separation and high brightness contrasts, with planet-to-star flux ratios typically below $10^{-10}$ in the visible regime \citep{TraubOppenheimer2010, Mennesson2016}. 

Coronagraphs and advanced wavefront sensing and control (WFS$\&$C) systems have been developed to overcome these challenges and have been successfully demonstrated in laboratories \citep{JPL, SoummerSPIE2024} and on ground-based telescopes \citep{GPI, SPHERE, SCExAO, MagAOX}. However, for ground-based telescopes, their on-sky performance is constrained by chromatic aberrations and, critically, by residual atmospheric turbulence, which introduces time-variable wavefront errors that degrade achievable  contrast limits \citep{Guyon2005}. 

The James Webb Space Telescope (JWST) has extended exoplanet characterisation capabilities to the mid-infrared, due to its stable space-based platform and broad spectral coverage beyond $\lambda > 3~\mu$m even without active WFS$\&$C. Coronagraphic observations using the Mid-Infrared Instrument (MIRI) and the Near-Infrared Camera (NIRCam) have demonstrated JWST’s capability to retrieve detailed atmospheric properties of exoplanets \citep{Hinkley2022, Carter2023, Miles2023}. Despite these advances, JWST’s high-contrast imaging remains limited at small angular separations \citep{Boccaletti2015, Danielski2018, Boccaletti2022}, where residual starlight and low angular resolution at longer wavelengths constrain sensitivity. Even with active WFS\&C, JWST would still be unable to access the reflected-light regime at shorter wavelengths, where higher angular resolution and improved detection limits are required to detect colder, close-in planets. Enhancing speckle suppression at these shorter wavelengths through active wavefront control, combined with advanced post-processing, is therefore essential for imaging smaller and colder exoplanets.

The Habitable World Observatory (HWO) is envisioned as the next flagship mission for ultraviolet, optical, and near-infrared astrophysics, combining general observatory science with the ambitious goal of directly imaging and characterising Earth-like exoplanets around nearby Sun-like stars \citep{NAS2021, NASA_HWO}. Achieving these objectives will require raw contrast level approaching $10^{-10}$ and picometre-level wavefront stability, well beyond capabilities of current facilities. 

The Nancy Grace Roman Space Telescope’s Coronagraph Instrument (Roman CGI) is designed to demonstrate some key technologies required to enable HWO. Roman CGI will be the first space-based coronagraphic instrument to employ dual deformable mirrors (DMs) and active wavefront control for direct imaging and spectroscopy of mature giant exoplanets and circumstellar environments \citep{Bailey2023, Kasdin2021}. Roman CGI aims to achieve raw contrast levels of $10^{-7}$ at small angular separations using WFS$\&$C algorithms such as Pair-wise Probing (PwP) and Electric Field Conjugation (EFC) \citep{Giveon2007SPIE, Giveon2011SPIE}, which together estimate and minimise the residual starlight electric field in a controlled region around the star known as the `dark zone (DZ)` (or `dark hole (DH)`). Roman thus serves as a critical technology pathfinder for HWO, enabling validation of coronagraphic performance, active control, and post-processing techniques for future exo-Earth detection.

During Roman CGI’s science observations, once the DZ is optimised, high-order WFS\&C is suspended. Probing the electric field requires DM probes, which would degrade the science image. In addition, wavefront corrections are computed through the Ground-in-the-Loop process, which introduces significant latency between data acquisition, ground-based analysis, and DM command upload, thereby reducing the effective observing efficiency on the science target. Touch-ups, defined as short sequences that remeasure the electric field with limited number of iterations to refresh the existing DZ, are performed but at cadences of once every $\sim$ 24 hours. 

As a result, the contrast of the DZ begins to degrade. Telescope slews between targets or telescope rolls are also performed without immediate re-optimisation, introducing additional wavefront errors as the system undergoes thermal relaxation. Only low-order control remains active (one correction every 600~s) \citep{Seo2025LOWFSC}. In this configuration, residual wavefront drift can gradually degrade contrast, especially at small separations where stability is most critical. Post-processing techniques such as Angular Differential Imaging (ADI) \citep{Marois2006} and Reference Differential Imaging (RDI) \citep{Smith1984} will therefore remain essential, although their performance is constrained by the limited telescope roll ($\pm15^{\circ}$) toward the inner working angle and by temporal speckle evolution, which reduces the ability of the reference library to represent the speckle patterns present in the science images.

To push beyond current limitations while exploiting the active optics of the Roman CGI, we investigate the use of deformable mirrors to apply controlled phase perturbations during reference star observations. We introduce a new method called \textit{High-Order Dithering} (HOD), in which we deliberately vary the reference PSFs to generate a diverse and customised library of speckle realisations that is designed to improve the empirical speckle model used in post-processing. In this study, we present a laboratory demonstration of the HOD technique, aimed at improving empirical speckle modelling and thereby enhancing post-processed contrast and planet detectability. A related upcoming ppaer will present numerical simulations of the HOD strategy applied to Roman Coronagraph \cite{altinier_inprep}. 

In Sect.~\ref{sec:observing} we outline the observing limitations and requirements for Roman CGI. In Sect.~\ref{sec:3_method} we describe our DM-based dithering approach, and in Sect.~\ref{sec:4_lab_demo} we present the experimental setup and sequence of runs. Sect.~\ref{sec:5_post_processing} details our data-processing pipeline, and Sect.~\ref{sec:6_results} reports the results for each dithering strategy. In Sect.~\ref{sec:7_discussion} we discuss how high-order dithering strategies can be implemented in Roman CGI, and Sect.~\ref{sec:conclusion} provides the conclusions and perspectives.

\section{Needs to improve the current observing scenarios}
\label{sec:observing}
\subsection{Requirement to reach deeper contrast}
The direct imaging of faint exoplanets at small angular separations requires sustained starlight suppression throughout the long observing sequences. This imposes stringent constraints on wavefront stability. Roman CGI targets raw contrast levels of better than $10^{-7}$ at separations of $6$--$9~\lambda/D$ separations, with post-processing aiming to improve sensitivity beyond $10^{-8}$ \citep{Krist2023e2e}. Achieving such performance is especially challenging at the inner working angle (IWA), where residual speckle noise dominates over photon noise \citep{OS11report}. 

Maintaining high contrast levels requires wavefront errors (WFE) to remain stable over several hours in order to limit speckle evolution. Roman CGI does not require the picometre-level stability envisioned for future missions such as HWO. However, contrast degradation is still expected on timescales of hours due to slow wavefront drift in the absence of high-order correction \citep{Krist2023e2e, Pogorelyuk_speckle_drift}. Such drift could, in principle, be mitigated by continuous high-order control or dark-hole maintenance \citep{Redmond2024}. In practice, Roman CGI operates with only low-order correction active during science observations, leaving higher-order modes to drift.

\subsection{Current Observing Scenarios}
\label{sec:current_os}
Roman CGI follows a structured observing sequence (OS) to optimise efficiency. In this baseline strategy, OS11 \cite{Krist2023e2e} illustrates a representative timeline in which a cycle will start with reference acquisitions after the DZ has been established. Reference acquisition is essential for post-processing, as it serves as a reference PSF library for speckle subtraction for RDI-based techniques.
Then it moves to the science target to start the observation at a positive roll angle and then a negative roll angle, within the maximum range of \(\pm 15^\circ\). These two roll positions rotate the astrophysical scene on the detector while leaving the quasi-speckle pattern unchanged, thereby providing the angular diversity needed for ADI. This cycle continues until it is due for touch-up, if necessary. During science imaging, high-order control is suspended, and only low-order control remains active at a slow cadence \citep{Seo2025LOWFSC}.

PSF subtraction is typically based on RDI in combination with PCA-based algorithms such as Karhunen–Loève Image Projection (KLIP) \citep{Soummer2012}. Temporal wavefront variations induced by telescope manoeuvres between targets can make the reference library less representative of the science data, limiting post-processing performance and the achievable contrast, particularly at the IWA. \SECT{}~\ref{sec:3_method} presents a method to increase reference diversity during reference observation. 

\section{Extending small-grid dithering: High-Order Dithering}
\label{sec:3_method}
To address the limitations described in \SECT{}~\ref{sec:observing}, we propose a new observing strategy, hereafter referred to as \emph{High-Order Dithering} (HOD). The method introduces known, small-amplitude perturbations defined in a modal basis during \emph{reference-star} acquisitions. By applying calibrated Zernike-mode patterns on the DM, we systematically sample quasi-static wavefront variations expected to affect the science sequence. The objective is to construct a more diverse reference library for post-processing. Rather than estimating the complex electric field, HOD enables an effective representation of the coherent and incoherent speckle field within the KLIP basis used for subtraction.

HOD builds upon the \emph{Small-Grid Dithering} technique developed for the JWST, which uses controlled tip and tilt offsets to introduce sub-pixel diversity in coronagraphic images and improve empirical PSF modelling \citep{Soummer2014, Lajoie2015}. Roman CGI, by contrast, includes DMs that enable active control of higher-order aberrations. HOD therefore extends JWST’s approach beyond tip and tilt by injecting calibrated higher-order dither patterns on the DM. The perturbations are applied exclusively during reference acquisition, ensuring that science images remain unaffected and that the method is compatible with Roman’s observing strategy. 

While the concept shares similarities with Coherent Differential Imaging (CDI) \citep{Baudoz2006,Potier2022,Redmond2024}, there are fundamental differences in scope and implementation. CDI introduces controlled DM probes during science exposures to estimate the complex speckle electric field and perform coherent subtraction. In contrast, HOD enriches the reference library during dedicated reference sequences, strengthening the empirical speckle model used by KLIP for subtraction. 

The strategy also relates to ground-based demonstrations, notably on the SCExAO instrument, where structured DM probes and telemetry-based approaches have been used to study quasi-static speckle behaviour and for WFS$\&$C \citep{Vogt2011, Singh2016}. HOD generalises these methods to a space-based coronagraph context by sampling higher-order modal content using the DM while retaining the simplicity of the baseline RDI observing sequence. 

\subsection{Dither strategies}
\label{sec:dither_strategies}
HOD introduces controlled aberrations expressed on a modal basis. However, the number of possible combinations increases exponentially with the number of modes (\(K\)). Given that each mode takes one of three discrete coefficients, \(\epsilon\in\{-1,0,+1\}\), there are \(3^K\) possible combinations. For 10 modes, the formal candidate space contains \(3^{10}\) patterns; sampling all of them is not required to obtain useful speckle diversity. Exhaustively sampling this parameter space would be impractical both experimentally and computationally, though sampling all mode combinations is not strictly necessary if an appropriate basis set is chosen.

In addition, two major constraints limit the feasible range of the dithering strategies: 
(i) the total time available for reference acquisition, since injecting a large number of modes increases the time dedicated on reference acquisitions; and (ii) the finite number of command slots available on the instrument for storing predefined dither patterns (see \SECT{}\ref{sec:7_discussion} for a further discussion of this limitation). 

To balance sampling diversity and operational efficiency, we investigated a series of strategies. 
\begin{enumerate}
    \item Single mode dithers over the full modal set (full single modes)
    \item Grouped single mode dithers by radial degree of the Zernike mode (grouped single modes)
    \item Linear combinations by radial degree of the Zernike mode (compact)
    \item Linear combinations by radial degree of the Zernike mode (extended) 
\end{enumerate}

These configurations enable a systematic exploration of the modal diversity while remaining consistent with the time and storage constraints of reference star observations. In all cases, the dither pattern ${\Delta}$ is expressed in a Zernike modal basis and applied on the DM. For a single mode dither, $\mathrm{\Delta}$ can be written as
\begin{equation}
   \Delta = \epsilon Z^{m}_n
\end{equation}
where \(\epsilon\) defines the coefficient applied to the mode,  \(n\) is the radial degree and \(m\) is the azimuthal order.

\paragraph{\textbf{Single mode dithers over the full modal set}} In this configuration, we apply dither patterns corresponding to individual Zernike modes taken over a predefined set. Each mode is injected independently with a coefficient \(\epsilon\in\{-1, 0,+1\}\), so that the dither pattern is
\begin{equation}
   \Delta = \sigma \epsilon Z^{m}_n. 
\end{equation}
where \(\sigma\) is the target amplitude, and the case \(\epsilon = 0\) corresponds to the unperturbed DM configuration. 

Roman CGI includes dedicated hardware for tip, tilt and focus control, as well as DMs for additional wavefront correction. We therefore select the first 19 Zernike modes after focus, as they are expected to have the strongest impact on speckle intensity and contrast degradation. 

For a set of \(K\) modes, this implementation contains \(3K\) acquired states, corresponding to the positive, null, and negative coefficient applied to each mode independently. Because the null state is identical for all modes, this corresponds to \(2K + 1\) distinct dither patterns. In practice, each mode is measured over multiple frames, resulting in a total of \(3K \times N_{\mathrm{frames}}\) acquired images. For \(K = 19\), the PSF reference library contains 39 distinct patterns. 

\paragraph{\textbf{Grouped single mode dithers by radial degree}} We group Zernike modes by radial degree \(n\), so that each dither set contains only the modes belonging to a single radial order. For a given radial degree, we include a selected set of azimuthal orders, containing up to \(K = n+1\) modes; focus is excluded at \(n=2\). The exact modes injected, together with their corresponding radial degree \(n\) and \(Z_k\) indices, are listed in Table~\ref{tab:grouped_single}. 

As in the ``Single mode dithers over the full modal set``, each mode is applied independently with coefficients \(\epsilon \in {-1, 0, +1} \). For a radial group containing \(K\) modes, this gives \(3K\) acquired states but only \(2K + 1 \) distinct dither patterns, since all modes share the null state. 

This strategy provides a structured way to test whether mode families sharing the same radial degree capture relevant modal diversity for PSF calibration, and to assess which radial groups contribute most effectively. The per-mode scheme is the same as in the single mode dither over the whole modal set strategy. The two strategies differ in the modal content of each library and in how the data were acquired. The full single mode library contains \(Z_5 - Z_{23}\) modes in a single library, whereas each grouped library contains only modes of one radial degree. The full single mode library was acquired in a dedicated amplitude sweep, while the grouped libraries are subsets of the master runs that also provide the linear-combination libraries (see \SECT{}\ref{sec:experiment_description}).

\paragraph{\textbf{Linear combinations by radial degree (compact)}} We define dither patterns as linear combinations of Zernike modes sharing the same radial degree \(n\). For a selected radial group containing \(K\) modes, each mode takes a binary sign, \(\epsilon\in\{-1,+1\}\), so that the combined dither is written as
\begin{equation}
    \Delta = \frac{\sigma}{\sqrt{K}} \sum_m \epsilon^{m}_n  Z^{m}_n, 
\end{equation}
where \(\sigma\) is the target root-mean-square (RMS) amplitude of the combined dither. 

Unlike the single-mode strategies, this configuration perturbs several modes simultaneously and therefore samples multiple directions in the modal space within a given radial family. The full binary set contains up to \(2^K\) distinct dither patterns. In practice, this contains a total of \(2^K \times N_{\mathrm{frames}}\) acquired images. 

\paragraph{\textbf{Linear combinations by radial degree (extended)}} We extend the compact configuration by adding the single-mode dithers associated with the same radial group. The resulting reference set therefore contains the \(2^K\) linear combination patterns together with the positive, null and negative single-mode states for each of the \(K\) modes. 

This configuration contains \( 2^K + 3K \) acquired states, which correspond to \(2^K + 2K + 1\) distinct dither patterns. In practice, this results in a total of \(2^K + 3K \times N_{\mathrm{frames}}\)acquired images. This extended set provides a wider sampling of the modal diversity while remaining restricted to a single radial degree.

\section{Laboratory Demonstration on HiCAT}
\label{sec:4_lab_demo}
The experiments were conducted on the High-Contrast Imager for Complex Aperture Telescopes (HiCAT) testbed \citep{SoummerSPIE2022, SoummerSPIE2024}. HiCAT is a high-contrast imaging facility developed at STScI to study coronagraphy with segmented-aperture space telescopes. The system employs a pupil with a 37 hexagonal segment IrisAO DM that serves as the telescope simulator, currently without central obstruction, and an Apodized Pupil Lyot coronagraph (APLC). Wavefront control is performed with two Boston Micromachines kilo-DMs, each with 952 active actuators (34 across the diameter), with one DM conjugated to a pupil plane and the second placed in an out-of-pupil plane. The facility is fully automated and can be operated remotely using a software infrastructure based on the CATKit2 hardware control library  \citep{Catkit2}. In this mode, HiCAT routinely achieves contrasts of $10^{-8}$ (monochromatic), $2\times10^{-8}$ in narrowband (3\%), and $6\times10^{-8}$ in broadband (9\%) \citep{SoummerSPIE2024}. 

In the experiments presented in this paper we limit the study to monochromatic light at $\lambda = 660$~nm. Moreover, the testbed is not operating in its standard performance configuration: we limit intentionally the HiCAT contrast performance to about $10^{-7}$ and we operate in open loop conditions once DZ is established, to mimic a CGI observing sequence, letting the DZ degrade naturally over time. We also inject aberrations with DMs to represent the observatory manoeuvres. This is necessary here to study the HOD approach at the level of the CGI contrast requirement.

\subsection{Experimental approach}
\label{sec:experiment_approach}
HiCAT captures the key elements needed for this study, although it does not reproduce the full Roman optical train or drift environment. We therefore assess the relative benefits of HOD under Roman-like conditions compared to the CGI operational baseline, rather than predict Roman's end-to-end performance. 

\begin{figure}[!h]
    \centering
    \includegraphics[width=\columnwidth]{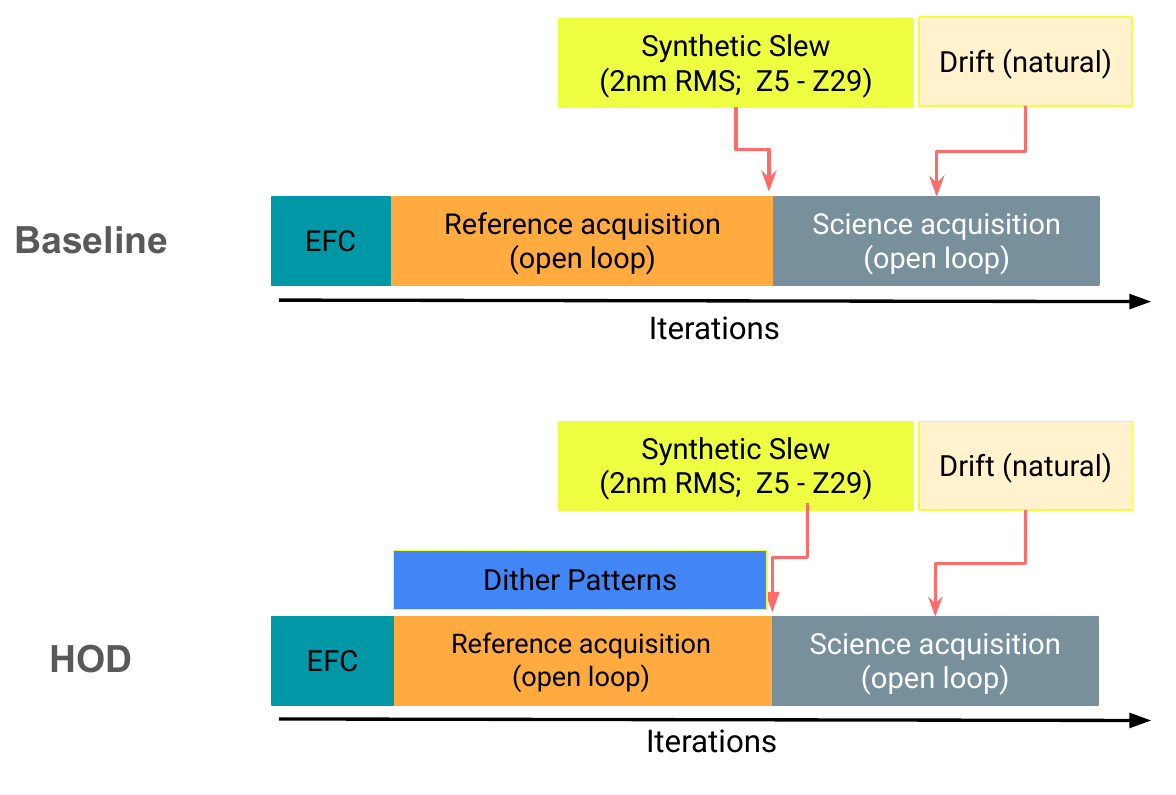}
    \caption{Schematic representation of the experimental runs on HiCAT. In both cases, a DZ is first established using EFC, followed by open loop reference acquisition and a science sequence obtained after application of the synthetic 2~nm offset. \textbf{Top:} undithered baseline reference acquisition. \textbf{Bottom:} reference acquisition with HOD. The science sequence is identical in both cases; only the reference library construction differs.}
    \label{fig:schematic_fig}
\end{figure}

\FIG{}\ref{fig:schematic_fig} illustrates the experimental sequences used on HiCAT to reproduce the parts of the Roman CGI observing sequence that matter most for post-processing. In both cases, an initial DZ is first established using EFC on the reference star, followed by acquisition of the reference images in open loop and a subsequent open-loop science sequence. We designed our experiments to emulate the reference and science acquisitions that follow establishment of the DZ. More specifically, our objective was to approximate the time-series aberration behaviour of Observing Scenario 11 (OS11) described by \citet{Krist2022OS11}, in which reference and science observations alternate after the required contrast has been reached. 

\begin{figure}[!h]
    \centering
    \includegraphics[width=\columnwidth]{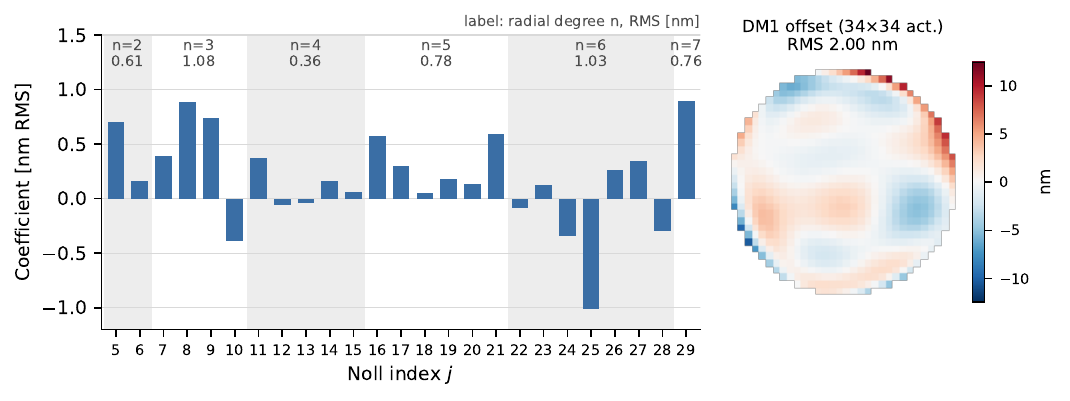}
    \caption{Synthetic 2~nm RMS offset applied between the reference and science acquisitions. \textbf{Left:} Zernike coefficients (Noll \(Z_5\)--\(Z_{29}\)), with the RMS amplitude of each radial degree \(n\) indicated. \textbf{Right:} resulting DM1 surface map over the \(34\times34\) actuator grid. The same offset was used in all runs.}
    \label{fig:slew_offset}
\end{figure}

Each experimental run therefore began with an EFC sequence to establish an initial $\sim10^{-7}$ DZ, followed by acquisition of the reference images. In order to emulate Roman observations, both the series of reference images and science were obtained in open-loop and therefore including natural drifts of the bench as a function of time. In addition, we emulate the additional mismatch introduced by telescope slews and thermal relaxation between targets by applying a controlled wavefront offset when transitioning from the reference to the science acquisition. Based on the specific OS11 model, we constructed this offset as a  random linear combination of 25 Zernike modes from Noll indices, \(Z_5\) to \(Z_{29}\), with coefficients drawn from a normal distribution using a fixed seed, so the same offset was applied in every run, and rescaled to a total root-mean-square (RMS) amplitude of 2~nm. From the reconstructed slew using the same seed in \FIG{}\ref{fig:slew_offset}, the offset was dominated by \(Z_7\)--\(Z_{10}\) and \(Z_{25}\)--\(Z_{29}\), and projects onto the tested groups \(Z_5\)--\(Z_6\), \(Z_{11}\)--\(Z_{15}\), \(Z_{16}\)--\(Z_{21}\) and \(Z_{22}\)--\(Z_{24}\). The science sequence therefore included the imposed offset and the ongoing natural drifts. We produce both undithered set (i.e. as closely representative as possible to a Roman CGI observing sequence at the contrast requirement level) and a dithered set that we will used to demonstrate the relative improvement using HOD dithering. Thus dithered and undithered runs differ only in referecne-library construction. 

To quantify the impact of HOD, we used the same-run zero-dither subsets as the baseline for the full-modal-set single-mode libraries. For the radial-group libraries, we use the dedicated undithered baseline runs. We restricted the analysis to Reference Differential Imaging (RDI) and did not attempt to simulate Angular Differential Imaging (ADI) that is part of the Roman CGI scenario. This simplification does not reduce the generality of the present study. 

\subsection{Experimental runs and parameters}
\label{sec:experiment_description}
\begin{figure}[htbp]
\centering
\includegraphics[width=\columnwidth]{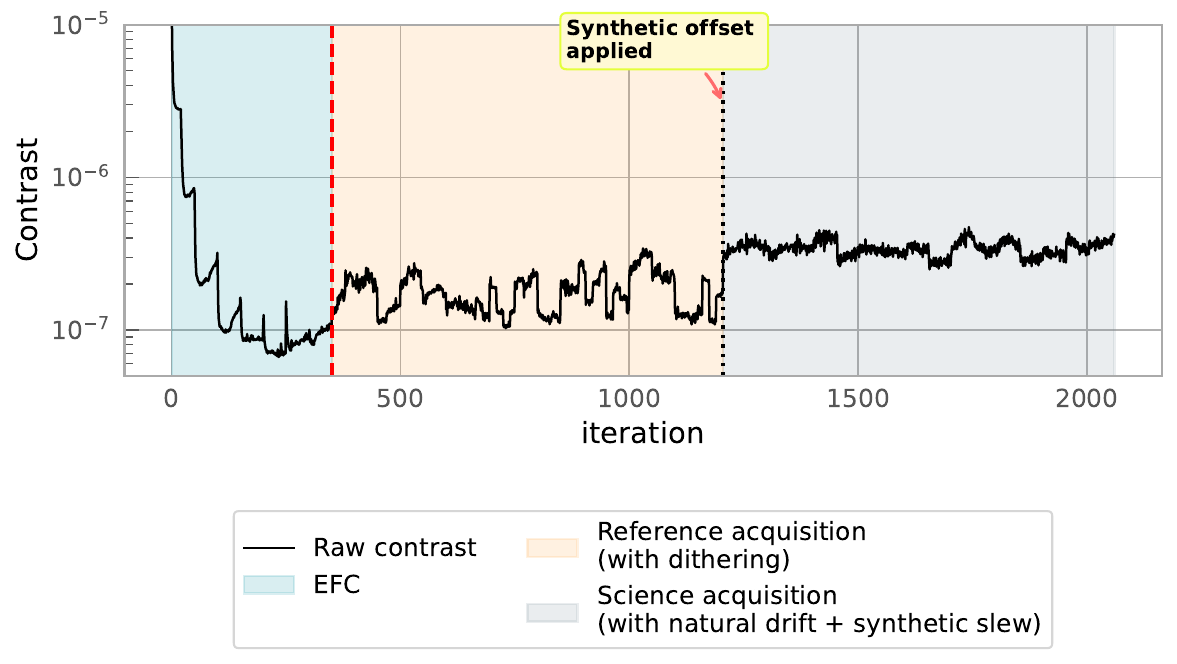} 
\caption{Mean raw contrast measured within the DZ as a function of iteration for a representative run. The sequence includes EFC, reference acquisition with 1.3~nm dithers, application of 2~nm offset, and the subsequent science acquisition. EFC is suspended, therefore subject to both natural testbed drifts, in addition to the 2nm wavefront offset for the simulated observatory slew.  The red dashed line indicates the end of the EFC, and the black dotted line marks the end of the reference acquisition. These experiments are not operated in the standard performance contrast of HiCAT, as we intentionally operate at the Roman CGI requirement level of $\sim10^{-7}$.}
\label{fig:run_timeline}
\end{figure}

Based on the framework in \SECT{}\ref{sec:experiment_approach}, we designed a set of master runs from which the different HOD reference libraries were derived. Each master run comprised three stages: an EFC sequence, followed by open loop reference star acquisition sequence containing the selected dither patterns, and science acquisition. \FIG{}\ref{fig:run_timeline} shows one representative run and illustrates how the EFC, reference acquisition, and science acquisition appear in the measured raw contrast evolution. 

\begin{figure}[htbp]
\centering
\includegraphics[width=.9\columnwidth]{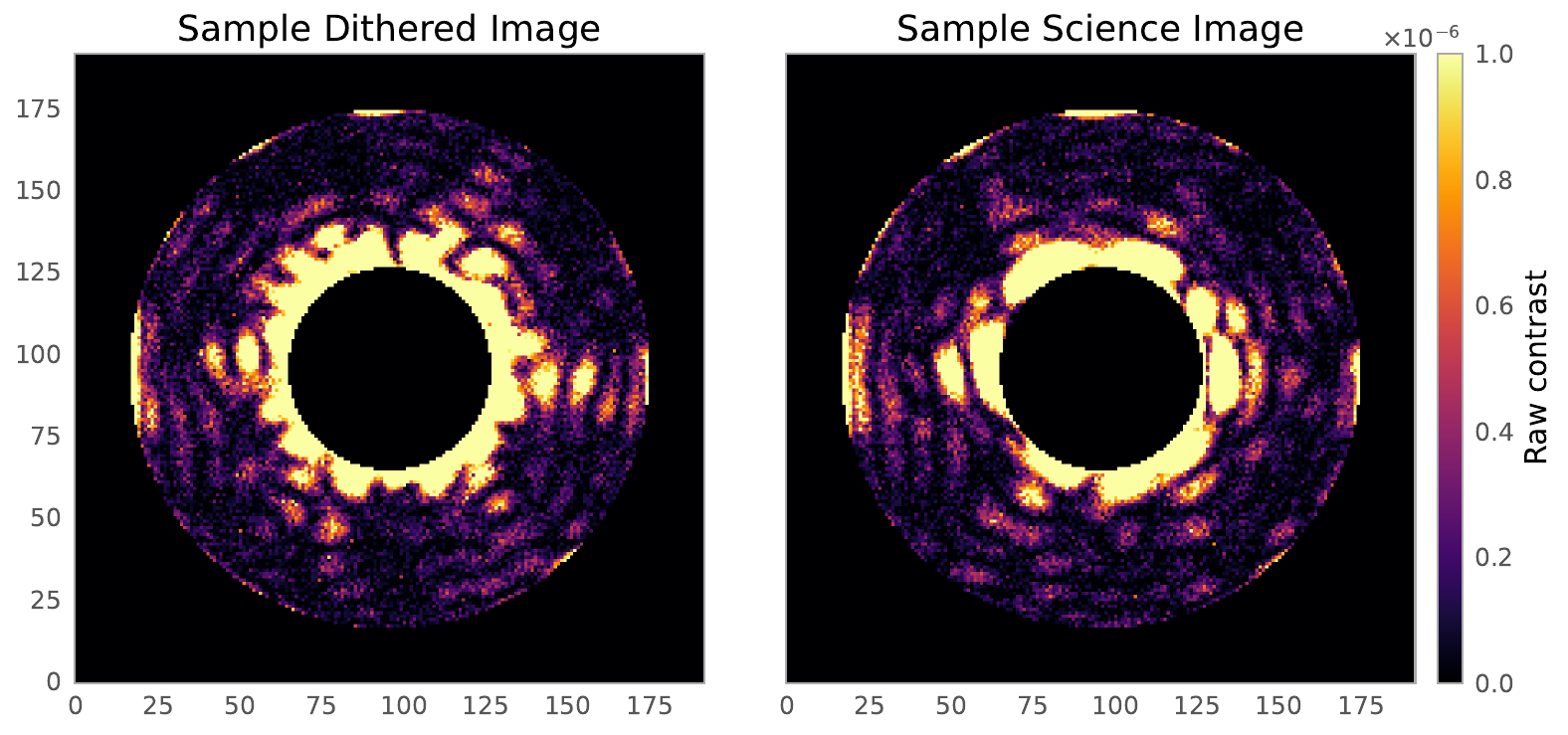} 
\caption{Example reference (left) and science (right) PSFs acquired on the HiCAT. Both images reflect the segmented pupil geometry of HiCAT and are therefore not representative of the monolithic PSF expected for Roman CGI. The reference PSF was acquired with an applied Zernike dither, whereas the science PSF was recorded after the application of the synthetic offset and without additional dithering. Both images are shown using the same logarithmic colour scale.}
\label{fig:sample_dither_and_science_image}
\end{figure}

For strategies organised by radial degree, each master run corresponded to one radial group and one dither amplitude. We recorded both linear combination dithers and associated single mode dithers within the same dataset, thereby constructing an extended reference set that sampled the same modal family with different levels of diversity. Each dither pattern was recorded over 10 frames, and we matched the length of the science sequence to the total number of reference frames in the corresponding extended set. This design allowed us to evaluate the grouped single mode and compact linear combination strategies during post-processing by extracting the relevant subsets from a common parent dataset rather than acquiring separate runs for each strategy. \FIG{}\ref{fig:sample_dither_and_science_image} shows representative reference and science PSFs from these acquisitions. The specific mode sets, amplitudes, number of dither patterns, and total frame counts used for each strategy are listed in the subsections and tables below. 

\subsubsection{Single mode dithers over the full modal set}
\label{sec:param_all_modes_single}

This dataset was designed to test the impact of dither amplitude on the performance of all single-mode reference library. We use the zero-dither frames of each run as its undithered baseline, reduced against the same science frames as the dithered library. The zero-dither frames were acquired during each mode. This design allows us to examine how the performance varies with dither amplitude while keeping the modal content fixed. 

We applied this strategy to the selected Zernike mode set corresponding to Noll indices \(Z_5\) to \(Z_{23}\), which includes the selected modes from radial degrees \(n = 2\) to \(n = 5\), excluding focus, and two modes at \(n = 6\). We injected RMS amplitudes from 0.3~nm to 6.6~nm, corresponding to approximately 15\% to 130\% of the synthetic slew imposed on top of the natural drifts. These amplitudes define the 11 reference libraries evaluated for this dataset. 

For each amplitude, we applied positive, null and negative coefficients to each mode independently and recorded 15 frames for each acquired state, yielding a total of \(N_{\mathrm{ref}} = 3 \times 15 \times N_{\mathrm{modes}}\) reference frames. These 57 acquired states correspond to 39 distinct dither patterns, because the null state is common to all modes. For the dithered sequences, we set the number of science frames equal to the number of reference frames, \(N_{\mathrm{sci}} = N_{\mathrm{ref}}\), whereas for the undithered sequence, \(N_{\mathrm{ref}} = N_{\mathrm{sci}}/3\). We compare the post-processed contrasts to the zero-dither baseline of the same run. The full dithered library contains all reference frames of the same run, including the null states, so its gain over the zero-dither library reflects the differences in modal content and temporal sampling. The full list of parameters appears in Table~\ref{tab:hod1}.

\begin{table}[htbp]
\caption{Experimental parameters for the all single-mode dithering dataset.}

\label{tab:hod1}
\centering
\scriptsize
\begin{tabularx}{\columnwidth}{XXXX}
\hline
\textbf{Mode set} & \textbf{\# Acquired states} & \textbf{\# Reference frames} & \textbf{Amplitude RMS (nm)} \\
\hline\hline
\(Z_{5}\)–\(Z_{23}\) & 57 & 855 & 0.3, 0.7, 1.3, 2.0, 2.7, 3.3, 4.0, 4.6, 5.3, 5.9, 6.6 \\
\hline
\end{tabularx}
\end{table}

\subsubsection{Grouped single mode dithers by radial degree}
\label{sec:param_grouped_single_modes}
For this dataset, we constructed grouped single mode reference libraries by retaining corresponding dither states from the parent dataset for each radial group and dither amplitude described in \SECT{}\ref{sec:experiment_description}. We acquired one dataset for each radial group and amplitude, and we used the dedicated un-dithered baseline open-loop runs, in which the slew offset is applied between reference and science acquisition. Table~\ref{tab:grouped_single} lists the radial groups, the number of acquired states, the total number of reference frames and the RMS amplitudes used for these libraries. The acquired state counts include repeated null commands, since the null state is common to all modes within a given radial group.

\begin{table}[htbp]
\caption{Experimental parameters for the grouped single-mode reference libraries.}
\label{tab:grouped_single}
\centering
\scriptsize
\begin{tabularx}{\columnwidth}{@{}XccX@{}}
\hline
\textbf{Modes} & \textbf{\# Acquired states} & \textbf{\# Frames} & \textbf{Amplitude RMS (nm)} \\
\hline\hline
\(\{Z_2^{-2}, Z_2^{+2}\}\)\\\(Z_5-Z_6\) & 6 & 60  & 0.4, 0.8, 1.2, 1.6, 1.9, 2.3, 2.7, 3.1 \\
\hline
\(\{Z_3^{-3}, Z_3^{-1}, Z_3^{+1}, Z_3^{+3}\}\)\\\(Z_7-Z_{10}\) & 12 & 120 & 0.4, 0.8, 1.2, 1.6, 1.9, 2.3, 2.7, 3.1 \\
\hline
\(\{Z_4^{-4}, Z_4^{-2}, Z_4^{0}, Z_4^{+2}, Z_4^{+4}\}\)\\\(Z_{11}-Z_{15}\)& 15 & 150 & 0.4, 0.8, 1.2, 1.6, 1.9, 2.3, 2.7, 3.1 \\
\hline
\(\{Z_5^{-5}, Z_5^{-3}, Z_5^{-1}, Z_5^{+1}, Z_5^{+3}, Z_5^{+5}\}\)\\\(Z_{16}-Z_{21}\)& 18 & 180 & 0.4, 0.8, 1.6, 1.9, 2.3, 2.7, 3.1, 3.5 \\
\hline
\(\{Z_6^{-6}, Z_6^{-4}, Z_6^{-2}\}\)\\\(Z_{22}-Z_{24}\)& 9 & 90  & 0.5, 1.1, 1.7, 2.3, 2.7, 2.9, 3.1, 3.5 \\
\hline
\end{tabularx}
\end{table}

\subsubsection{Linear combination by radial degree (compact set)}
\label{sec:linear_combination}

For this dataset, we constructed compact linear combination reference libraries by retaining only the mixed-mode dither states from the parent dataset for each radial group and dither amplitude described in \SECT{}\ref{sec:experiment_description}. We acquired one dataset for each radial group and amplitude, and we used the dedicated un-dithered baseline open-loop runs, in which the slew offset is applied between reference and science acquisition. Table~\ref{tab:compact_linear} lists the radial groups, the number of acquired states, the total number of reference frames, and the RMS amplitudes used for libraries. 

\begin{table}[htbp]
\caption{Experimental parameters for the compact linear-combination reference libraries.}
\label{tab:compact_linear}
\centering
\scriptsize
\begin{tabularx}{\columnwidth}{@{}XccX@{}}
\hline
\textbf{Modes} & \textbf{\# Acquired states} & \textbf{\# Frames} & \textbf{Amplitude (nm)} \\
\hline\hline
\(\{Z_2^{-2}, Z_2^{+2}\}\)\\\(Z_5-Z_6\) & 4  & 40  & 0.4, 0.8, 1.2, 1.6, 1.9, 2.3, 2.7, 3.1 \\
\hline
\(\{Z_3^{-3}, Z_3^{-1}, Z_3^{+1}, Z_3^{+3}\}\)\\\(Z_7-Z_{10}\)& 16 & 160 & 0.4, 0.8, 1.2, 1.6, 1.9, 2.3, 2.7, 3.1 \\
\hline
\(\{Z_4^{-4}, Z_4^{-2}, Z_4^{0}, Z_4^{+2}, Z_4^{+4}\}\)\\\(Z_{11}-Z_{15}\) & 32 & 320 & 0.4, 0.8, 1.2, 1.6, 1.9, 2.3, 2.7, 3.1 \\
\hline
\(\{Z_5^{-5}, Z_5^{-3}, Z_5^{-1}, Z_5^{+1}, Z_5^{+3}, Z_5^{+5}\}\)\\\(Z_{16}-Z_{21}\) & 64 & 640 & 0.4, 0.8, 1.6, 1.9, 2.3, 2.7, 3.1, 3.5 \\
\hline
\(\{Z_6^{-6}, Z_6^{-4}, Z_6^{-2}\}\)\\\(Z_{22}-Z_{24}\)& 8  & 80  & 0.5, 1.1, 1.7, 2.3, 2.7, 2.9, 3.1, 3.5 \\
\hline
\end{tabularx}
\end{table}

\subsubsection{Linear combination by radial degree (extended set)}
For this dataset, we constructed extended linear-combination reference libraries by retaining the full set of dither states from the parent dataset for each radial group and dither amplitude described in \SECT{}\ref{sec:experiment_description}. We acquired one dataset for each radial group and amplitude, and we used the dedicated undithered baseline open-loop runs, in which the slew offset is applied between reference and science acquisition. Table~\ref{tab:linear_comb} lists the radial groups, the number of acquired states, the total number of reference frames, and the RMS amplitudes used for these libraries. 

\begin{table}[htbp]
\caption{Experimental parameters for the extended linear-combination reference libraries.}
\label{tab:linear_comb}
\centering
\scriptsize
\begin{tabularx}{\columnwidth}{@{}XccX@{}}
\hline
\textbf{Modes} & \textbf{\# Acquired states} & \textbf{\# Frames} & \textbf{Amplitude RMS (nm)} \\
\hline\hline
\(\{Z_2^{-2}, Z_2^{+2}\}\)\\\(Z_5-Z_6\)  & 10  & 100  & 0.4, 0.8, 1.2, 1.6, 1.9, 2.3, 2.7, 3.1 \\
\hline
\(\{Z_3^{-3}, Z_3^{-1}, Z_3^{+1}, Z_3^{+3}\}\)\\\(Z_7-Z_{10}\) & 28 & 280 & 0.4, 0.8, 1.2, 1.6, 1.9, 2.3, 2.7, 3.1 \\
\hline
\(\{Z_4^{-4}, Z_4^{-2}, Z_4^{0}, Z_4^{+2}, Z_4^{+4}\}\)\\\(Z_{11}-Z_{15}\) & 47 & 470 & 0.4, 0.8, 1.2, 1.6, 1.9, 2.3, 2.7, 3.1 \\
\hline
\(\{Z_5^{-5}, Z_5^{-3}, Z_5^{-1}, Z_5^{+1}, Z_5^{+3}, Z_5^{+5}\}\)\\\(Z_{16}-Z_{21}\)  & 82 & 820  & 0.4, 0.8, 1.6, 1.9, 2.3, 2.7, 3.1, 3.5 \\
\hline
\(\{Z_6^{-6}, Z_6^{-4}, Z_6^{-2}\}\)\\\(Z_{22}-Z_{24}\) & 17  & 170  & 0.5, 1.1, 1.7, 2.3, 2.7, 2.9, 3.1, 3.5 \\
\hline
\end{tabularx}
\end{table}

\section{Data Processing}
\label{sec:5_post_processing}
Post-processing is performed with the KLIP algorithm \citep{Soummer2012}, using a KL basis constructed from the reference library to model the stellar PSF in science images. The size of the reference library depends on the number of injected dither states. For each data set, we select a single global truncation rank \(K\), and apply it uniformly across the DZ, \(r \in [3.4,8.7]\,\lambda/D_{lyot}\). We scan \(K = 1,\ldots,N_{\mathrm{ref}}-1\) and choose the value that minimises the throughput-corrected \(5\sigma\) contrast averaged over the DZ. The resulting \(K\) is then used for all comparisons within that data set, ensuring a consistent basis for comparison.

We quantify performance using the post-processed \(5\sigma\) contrast limit. This quantity is estimated from the KLIP-subtracted science images by computing the \(5\sigma\) contrast curve as a function of angular separation. The residual noise is estimated from the standard deviation of the residual intensity in concentric annuli. At small angular separations, where the number of samples is limited, we apply the small-sample statistics correction of \citet{Mawet2014}. To account for algorithmic attenuation, we estimate the throughput from the injection and recovery of synthetic off-axis companions and apply the corresponding correction to the contrast curve. 

To quantify the benefit of high-order dithering, we define the sensitivity gain $G(r)$ as the ratio of the throughput-corrected $5\sigma$ contrast obtained with the baseline reference library, $C^{5\sigma}_{\mathrm{baseline}}(r)$, to that obtained with dithered references, $C^{5\sigma}_{\mathrm{dither}}(r)$:

\begin{equation}
G(r) = \frac{C^{5\sigma}_{\mathrm{baseline}}(r)}{C^{5\sigma}_{\mathrm{dither}}(r)}.
\end{equation}
A gain $G(r) > 1$ therefore indicates an improvement in throughput-corrected $5\sigma$ contrast at angular separation $r$ when HOD is applied.

\section{Performance of High Order Zernike Dithers}
\label{sec:6_results}
\subsection{Single mode dithers over the full modal set}
\label{sec:6-1_single_modes_results}
\begin{figure}[!ht]
    \centering
    \includegraphics[width=.9\columnwidth]{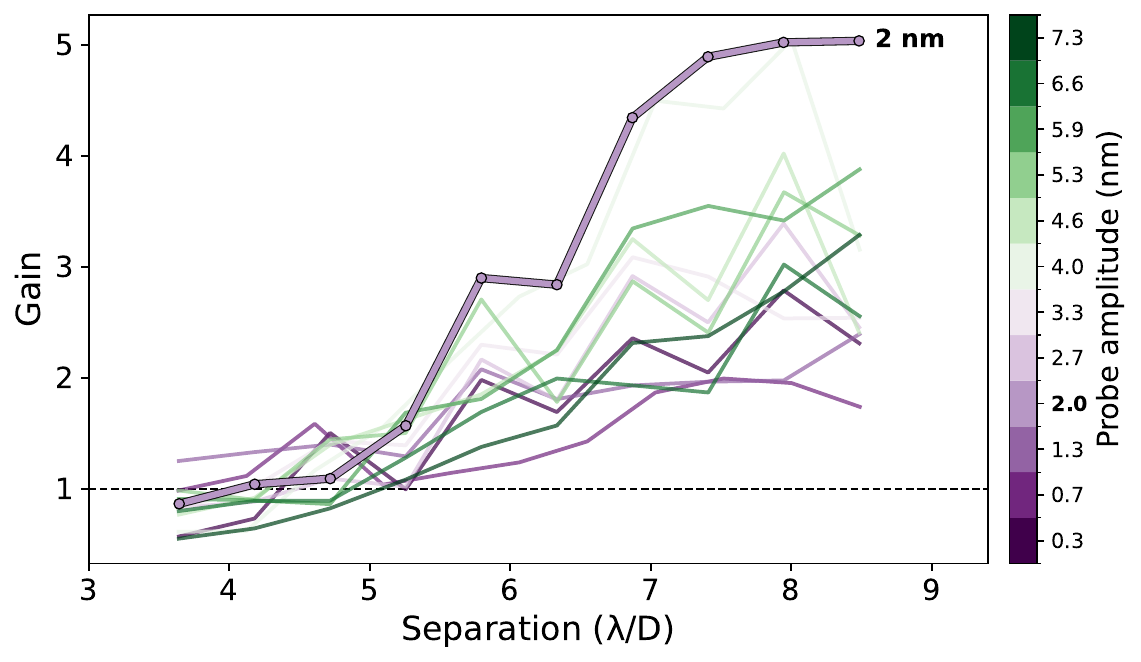}
    \caption{Contrast-limit gain G(r) as a function of angular separation for the full-modal-set single mode libraries. Each dithered library is compared with the zero-dither library in the same run against the same science dataset. All science sequences include the 2~nm synthetic drift.}
    \label{fig:gain_single_no_baseline}
\end{figure}

\FIG{}~\ref{fig:gain_single_no_baseline} presents the contrast-limit gains \(G(r)\) for the full-modal-set single-mode library relative to the zero-dither baseline of each run, with \(2\,\mathrm{nm}\) RMS injected drift in the science data. The mean gain across the DZ ranges from 1.5 to 3.0 over the tested amplitudes. Below ~5 \(\lambda/D\), gains are generally smaller. Stronger gains are recovered at larger separations, with the \(2\,\mathrm{nm}\) dither amplitude case reaching approximately \(G = 5\) beyond ~7\(\lambda/D\). Larger dither amplitudes do not consistently yield larger gains.

\begin{figure*}[!htbp]
    \centering
    \includegraphics[width=\textwidth]{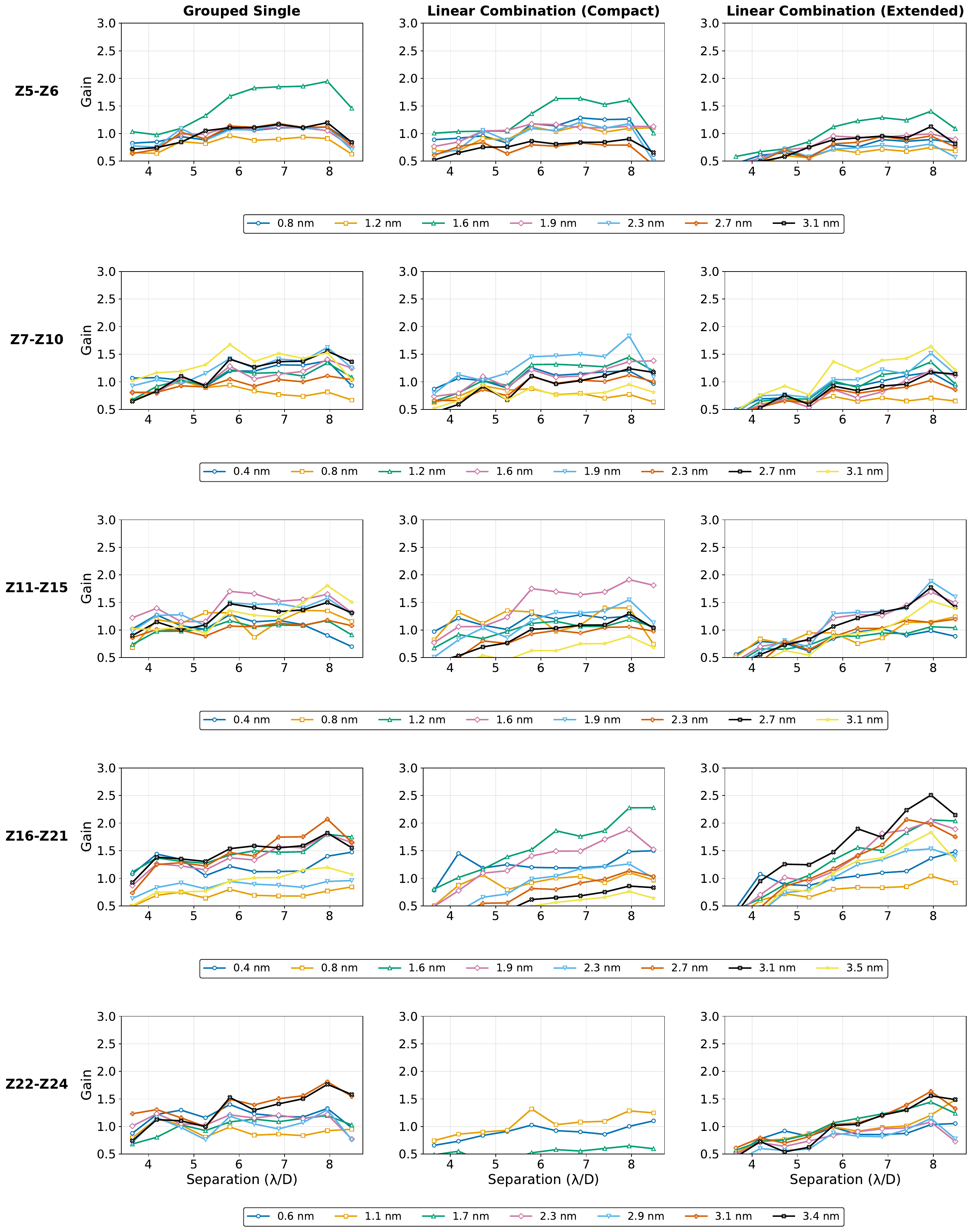}
    \caption{Contrast gain \(G(r)\) for multiple Zernike mode groups as a function of separation \((\lambda/D)\) at various probe RMS amplitudes. Columns represent different probe configurations: Grouped Single, Linear Combination (Compact), and Linear Combination (Extended). Rows show results for different Zernike mode groups: \(Z_5\)–\(Z_6\), \(Z_7\)–\(Z_{10}\), \(Z_{11}\)–\(Z_{15}\), \(Z_{16}\)–\(Z_{21}\), and \(Z_{22}\)–\(Z_{24}\). The legends indicate the probe amplitude in nm for each configuration.}
    \label{fig:multi_gain}
\end{figure*}

\subsection{Grouped single mode dithers by radial degree}
\label{sec:grouped_single_modes_result}
The grouped single mode results by radial degree are shown in the first column of \FIG{}\ref{fig:multi_gain}. Performance varies across the different radial groups, both in amplitude dependence and in angular separation at which the gains are observed. For most radial groups, the strongest gains are recovered beyond $5\,\lambda/D$, with the \(Z_{16} - Z_{21}\) group providing the highest peak of \(G_{max} = 2.07\) between \( 7 - 8 \lambda/D\) and mean gain of \(G = 1.46\) across the DZ.

For the \(Z_5-Z_6\) \((n=2)\) group, we do not observe gains for all injected amplitudes except one dither amplitude. We obtain the best performance in this group with the dither amplitude at \(\sigma = 1.6 \,\mathrm{nm}\), yielding a maximum gain of \(G_{max} = 1.95\) between \( 7 \, - 8 \lambda/D\), with a mean gain of \(G = 1.50\) across the DZ. 

For the \(Z_{7}-Z_{10}\) \((n=3)\) group, most amplitudes degrade contrast below \( 5 \lambda/D\), while gains increase in the outer part of DZ. The best performance occurs at \(\sigma = 3.1 \,\mathrm{nm}\), yielding a maximum gain of \(G_{max} = 1.68\) between \( 5 \, - 6 \lambda/D\), with a mean gain of \(G = 1.32\) across the DZ. 

For the \(Z_{11} - Z_{15}\) ($n=4$) group, several injected amplitudes improve the contrast limit below  \(5 \lambda/D\), while gains continue to increase in the outer part of the DZ. We obtain the best performance in this group with dither amplitude at \(\sigma = 3.1 \,\mathrm{nm}\), yielding a maximum gain of \(G_{max} = 1.8\) between \( 7 \, - 8 \lambda/D\), with a mean gain of \(G = 1.27\) across the DZ. 

For the \(Z_{16} - Z_{21}\) ($n=5$) group, several injected amplitudes also improve the contrast limit below \( 5 \lambda/D\) and continue to improve toward larger separations. We obtain the best performance in this group with dither amplitude at \(\sigma = 2.7 \,\mathrm{nm}\), yielding a maximum gain of  \(G_{max} = 2.07\) between \( 7 \, - 8 \lambda/D\) and a mean gain of \(G = 1.46 \) across the DZ. 

For the \(Z_{22} - Z_{24}\) ($n=6$) group, we recover the strongest gains in the outer part of the DZ. We obtain the best performance in this group with dither amplitude at \(\sigma = 3.1 \,\mathrm{nm}\), yielding a maximum gain of \(G_{max} = 1.81\) between \( 7 \, - 8 \lambda/D\), with a mean gain of \(G = 1.4\) across the DZ. 

\subsection{Linear combination by radial degree (compact set)}
\label{sec:compact_result}
The compact linear-combination results are shown in the second column of \FIG{}~\ref{fig:multi_gain}. Performance depends on both the radial group and the dither amplitude. For most radial groups, we recover the strongest gains beyond \(5 \, \lambda/D\), with the highest values occurring between \(6 \, - 8 \, \lambda/D \). We obtain the best performance in this dithering strategy for the \(Z_{16} - Z_{21}\) group at a dither amplitude of  \(1.6 \mathrm{nm} \), where the maximum gain reaches \(G_{max} = 2.28\) between \( 7 \, - 8 \lambda/D\) and the mean gain reaches \(G = 1.59\). 

For the \(Z_{5} - Z_{6}\) ($n=2$) group, only one dither amplitude yields clear gains. The best performance occurs at \(\sigma = 1.6 \, \mathrm{nm}\), yielding a maximum gain of \(G_{max} = 1.64\) between  \( 6 \, - 7 \lambda/D\), with a mean gain of \(G = 1.29\) across the DZ.

For the \(Z_{7} - Z_{10}\) ($n=3$) group, we do not observe gains below \( 5 \lambda/D\), while gains increase in the outer part of DZ. We obtain the best performance in this group at a dither amplitude of \(\sigma = 1.9 \, \mathrm{nm}\), yielding a maximum gain of \(G_{max} = 1.83\) between \( 7 \, - 8\lambda/D\), with a mean gain of \(G = 1.29\) across the DZ.

For the \(Z_{11} - Z_{15}\) ($n=4$) group, we also observe limited gains below \( 5 \lambda/D\). The best performance occurs at \(\sigma = 1.6\, \mathrm{nm}\), yielding a maximum gain of \(G_{max} = 1.91\) between  \( 7 \, - 8 \lambda/D\), with a mean gain of \(G = 1.46\) across the DZ.

For the \(Z_{16} - Z_{21}\) ($n=5$) group, we recover gains only for a limited subset of dither amplitudes, with the strongest improvement occurring at larger separations. The best performance occurs at \(\sigma = 1.6\, \mathrm{nm}\), yielding a maximum gain of \(G_{max} = 2.28\) between  \( 7 \, - 8 \lambda/D\), with a mean gain of \(G = 1.59\) across the DZ.

For the \(Z_{22} - Z_{24}\) ($n=6$) group, we only recover limited gains across the tested dither amplitudes, and most of the cases degrade the contrast limit. The best performance occurs at \(\sigma = 1.1\, \mathrm{nm}\), yielding a maximum gain of \(G_{max} = 1.32\) between  \( 5 \, - 6 \lambda/D\), with a mean gain of \(G = 1.05\) across the DZ.

\subsection{Linear combination by radial degree (extended set)}
\label{sec:extended_result}
The extended linear combination results are shown in the third column of \FIG{}~\ref{fig:multi_gain}. We find that performance again depends on both the radial group and the dither amplitude. For most radial groups, we recover the strongest gains beyond \( 5 \, \lambda/D\), with the peak gains occurring between \( 7 \, - 8 \lambda/D\). We obtain the best performance in this dither strategy for the \(Z_{16}-Z_{21}\) \((n=5)\) group at a dither amplitude of \(\sigma = 3.1\,\mathrm{nm}\), yielding a maximum gain of \(G_{max} = 2.51\) between \( 7 \, - 8 \lambda/D\), with a mean gain of \(G = 1.58\) across the DZ.

For the \(Z_{5} - Z_{6}\) ($n=2$) group, we recover only limited gains across the tested dither amplitudes. The best performance occurs at \(\sigma = 1.6 \,\mathrm{nm}\), yielding a maximum gain of \(G_{max} = 1.40\) between \( 7 \, - 8 \lambda/D\), with a mean gain of \(G = 1.02\) across the DZ.

For the \(Z_{7} - Z_{10}\) ($n=3$) group, we recover gains primarily beyond \(5 \, \lambda/D\). The best performance occurs at \(\sigma = 3.1 \,\mathrm{nm}\), yielding a maximum gain of \(G_{max} = 1.64\) between \( 7 \, - 8 \lambda/D\), with a mean gain of \(G = 1.11\) across the DZ.

For the \(Z_{11} - Z_{15}\) ($n=4$) group, we recover the strongest gains beyond \(5 \, \lambda/D\). The best performance occurs at \(\sigma = 1.9 \,\mathrm{nm}\), yielding a maximum gain of \(G_{max} = 1.88\) between \( 7 \, - 8 \lambda/D\), with a mean gain of \(G = 1.13\) across the DZ.

For the \(Z_{16} - Z_{21}\) ($n=5$) group, we recover the strongest gains beyond \(5 \, \lambda/D\). The best performance occurs at \(\sigma = 3.1 \,\mathrm{nm}\), yielding a maximum gain of \(G_{max} = 2.51\) between \( 7 \, - 8 \lambda/D\), with a mean gain of \(G = 1.58\) across the DZ.

For the \(Z_{22} - Z_{24}\) ($n=6$) group, we recover the strongest gains at larger separations. The best performance occurs at \(\sigma = 3.1 \,\mathrm{nm}\), yielding a maximum gain of \(G_{max} = 1.64\) between \( 7 \, - 8 \lambda/D\), with a mean gain of \(G = 1.06\) across the DZ.

\section{Discussion}
\label{sec:7_discussion}
\subsection{Differences with the Roman coronagraph setup}
\label{sec:roman_differences}
Roman CGI and HiCAT share the essential elements of a high-contrast imaging architecture, namely a dual-DM layout, an apodised Lyot coronagraph, and dark-hole optimisation using EFC. However, there are differences in telescope architecture, pupil geometry, coronagraph design, and the magnitude and timescale of wavefront drift. These factors modify the detailed speckle response. We do not use HiCAT to reproduce the full Roman optical train or thermal behaviour, and no low-order wavefront sensing and control operates during our experiments. We therefore interpret the results as demonstrating the \emph{relative} benefit of high-order dithering under Roman-like conditions, rather than providing an end-to-end prediction for Roman. Within this scope, the trends observed on HiCAT provide guidance for designing and testing dithering strategies in Roman simulations and, ultimately, for informing on-sky operations. A dedicated optimisation for the Roman instrument model will be required.

\subsection{Dithering strategy (1) : Single mode dithers over the full modal set}
\label{sec:disc_grouped_singles}
The full-modal-set single-mode results characterise the performance of a reference library constructed from isolated Zernike perturbations. This dataset uses the zero-dither frames from each run as undithered reference library. Although we observe mean gains of 1.5--3.0 and peak gain up to 5 from 7--9 \(\lambda /D \) relative to the zero-dither reference library, the full dithered library samples the wavefront variation at three times the cadence of the zero-dither library. The measure gains therefore include the effects of both dither diversity and denser temporal sampling. 

The observed trends suggest that dither amplitude is an important control parameter, but increasing the amplitude alone is not sufficient to deliver uniform gains across the DZ. This dataset therefore provides a useful reference point for comparison with the more structured reference libraries and amplitude ranges explored in the following sections.

\subsection{Dithering strategy (2): grouped single-mode by radial degree}
Grouping Zernike modes by radial degree \(n\) allows us to reduce the number of injected dithers while probing how azimuthal diversity at a fixed radial scale affects the speckle field. In a non-coronagraphic system, Zernike mode of increasing radial degree exhibit finer structures in the pupil and contain higher spatial frequencies. In a coronagraphic system, these structural differences cannot be directly interpreted in terms of where speckle perturbations appear in the focal plane. Grouping modes by radial degree therefore provides an empirical way to test whether families of modes sharing the same radial order, but different azimuthal structure, enrich the reference library in a way that improve KLIP performance as a function of angular separation.  

In practice, the grouped single mode results show a broad tendency for stronger gains at larger separation, although the detailed responses remains group-dependent. At \(4 \, - 5 \lambda/D\), the gains are generally smaller and more variable across radial groups and dither amplitudes than at larger separations, with the range from  \(G = 0.6 - 1.3\) (\(\Delta m = -0.55 - 0.28 \) mag). Stronger gains are generally recovered beyond \(5 \, \lambda/D\), most often between  \( 7 \, - 8 \lambda/D\), although some groups peak closer in. Among the tested families, \(Z_{16} - Z_{21}\) provides the strongest overall performance, reaching a mean gain of \(G = 1.46\) (\(\Delta m = 0.41\) mag) and a peak of \(G_{\max} = 2.07\) (\(\Delta m = .79\) mag). Other groups show related outer DZ gains, but with a different peak gains, preferred dither amplitudes, and in some cases, different peak separations.

This pattern indicates that radial degree alone does not determine where the strongest improvements appear in the focal plane. The measured speckle field is shaped not only by the intrinsic modal structures, but also by coronagraphic filtering and post-processing. This strategy should therefore be interpreted as an empirical way of structuring azimuthal diversity at a fixed radial scale, rather than as a precise spatial mode. Its main value lies in isolating the response of specific mode families while maintaining a limited reference library size. In that sense, this strategy provides a useful intermediate baseline between the full modal set single mode library.

\subsection{Dithering strategy (3): linear-combination (compact)}
\label{sec:disc_combinations}
We now turn to linear combinations of Zernike modes. Here, several modes are perturbed simultaneously within a given radial group, rather than being applied one at a time as in the single mode strategies. The goal is to enrich the reference library by sampling multiple directions in the underlying aberration space, thereby giving KLIP access to a broader set speckle realisations for empirical PSF modelling. By varying both the sign pattern and the amplitude, we probe how multi-mode perturbations influence speckle subtraction across the dark zone.

The compact set results show a clear improvement over the grouped single mode libraries for several modal families. In most cases, the gains increase toward larger separations, with the strongest performance recovered beyond \(5 \, \lambda/D\) and often between \(7 \, - 8 \lambda/D\). The best result is obtained for the \(Z_{16} - Z_{21}\) group, which reaches \(G_{\max} = 2.28 \) \( (\Delta m = 0.90 \) mag) and a mean gain of \(G_ = 1.59 \) \( (\Delta m = 0.5\) mag) across the DZ. Other groups also benefit from the compact linear combination approach, but the response remains dependent on both the modal family and the selected dither amplitude. In particular, gains at the smaller tested amplitude generally remain close to 1. 

These results indicate that simultaneous multi-mode perturbations can provide a more effective reference library construction than isolated single mode dithers in some modal families, although this benefit is not systematic and depends on both the modal content and the dither amplitude. The compact strategy should therefore be interpreted as a controlled increase in reference library diversity within a restricted modal family, rather than as a general improvement across all modal families. It provides an intermediate step between grouped single mode dithers and the broader sampling of the extended set strategy, while already delivering larger peak gains in favourable cases. 

\subsection{Dithering strategy (4): linear-combination (extended)}
The extended linear combination strategy builds on the compact set by combining the multi-mode perturbations of the compact set with their associated single mode dithers, thereby providing most diverse reference library construction tested in this study. 

This strategy delivers the highest peak gains measured among the radial-group libraries, with the best performance obtained for the \(Z_{16} - Z_{21}\) group at a dither amplitude of \(\sigma = 3.1 \mathrm{nm}\), reaching \(G_{\max} = 2.51\) (\(\Delta m = 1.0\) mag) and a mean gain of \(G = 1.58\) (\(\Delta m = 0.5\) mag) across the DZ. At the same time, the benefit is not uniform across modal families, such as \(Z_{5} - Z_{6}\), increasing the dither diversity in the reference library does not improve the peak or the mean gain across the DZ. 

This shows that expanding the reference library can further improve the peak performance in favourable cases, but does not guarantee stronger gains for every modal family. The extended set results, therefore could strengthen the case for broader reference library diversity, while also showing that this diversity must remain well matched to the modal content that is actually relevant to the science-reference mismatch. 

\subsection{Roles of modal structure and dither amplitude} 
\label{sec:role-amplitude-modal-structure}
By comparing the performance trends in \FIG{}\ref{fig:multi_gain} across strategies (2), (3), and (4), we can examine the how post-processing gain depends jointly on modal family and dither amplitude for reference libraries. The selected modal family determines which speckle variations the dithers introduce, while the amplitude sets their strength. The reference library then determines how these variations are sampled and represented in the KLIP basis. Their combined effect governs how well the reference library represents the science speckle field.

\begin{figure}[htbp]
    \centering
    \includegraphics[width=\columnwidth]{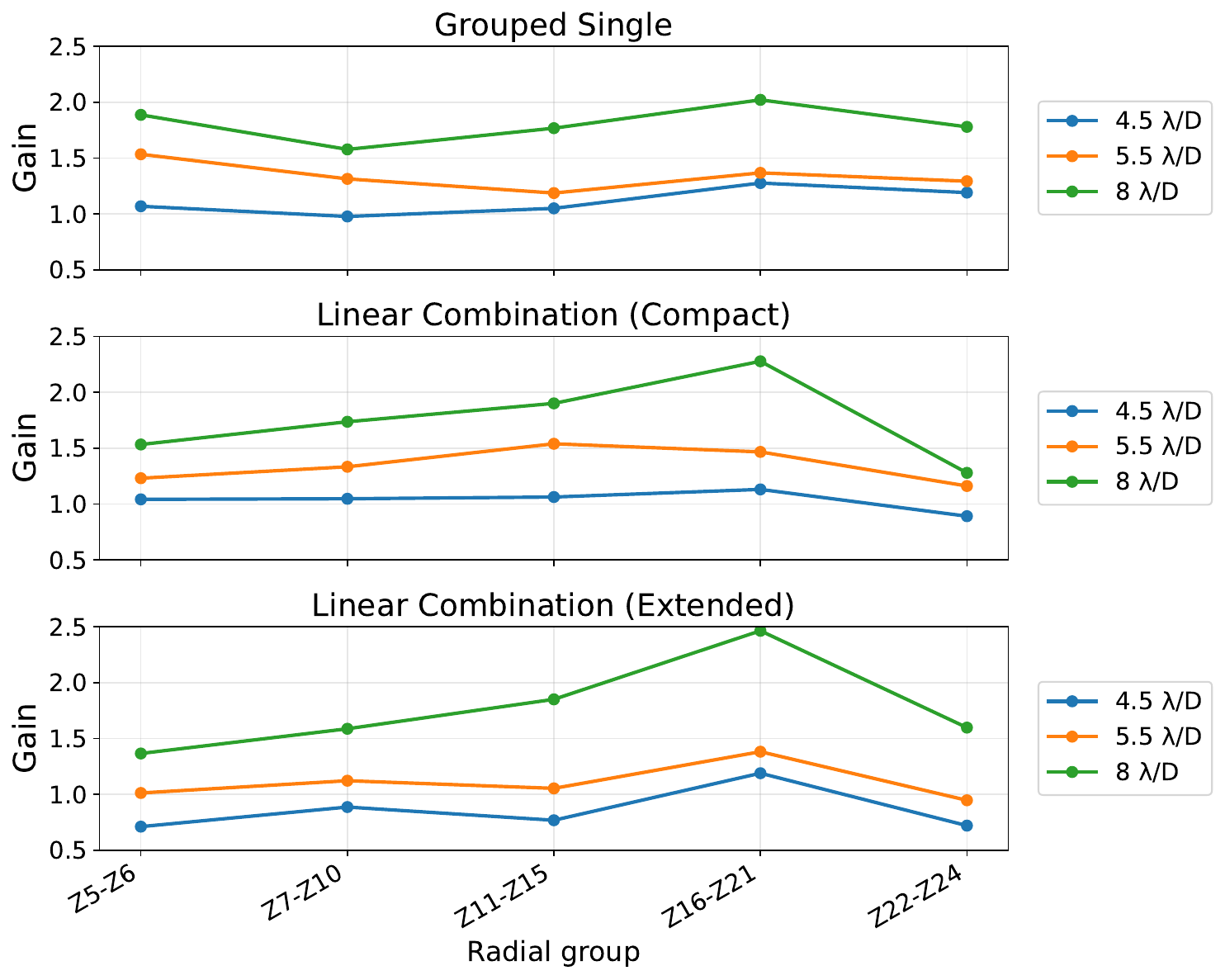}
    \caption{Best contrast gain for each radial group and HOD library construction at representative separations. Each point is the maximum over all tested dither amplitudes, illustrating the joint dependence on modal family, separation, and library construction.}
    \label{fig:modal_amplitude_summary}
\end{figure}

To summarise these coupled dependencies, \FIG{}\ref{fig:modal_amplitude_summary} shows, for each radial group and library construction, the best gain obtained over all tested dither amplitudes at three representative separations. This optimised-over-amplitude view shows that the strongest gains are obtained only for specific modal families and separations, rather than uniformly increasing dither amplitude.

The first point is evident from the strong differences between radial families. Some families, most notably \(Z_{16} - Z_{21}\), produce large gains across the three radial-group strategies whereas others, such as \(Z_{5} - Z_{6}\) and  \(Z_{22} - Z_{24}\), do not benefit as strongly from the broader multi-mode libraries. This shows that not all modal families contribute equally to empirical PSF modelling in these experiments. This behaviour can be interpreted as a form of ``modal blindness``: if a dither mode produces only a weak intensity response in the DZ, it contributes little useful diversity to the reference library. Such modes may also play only a limited role in the effective drift seen in the science data, either because their response is attenuated by the system or because they are only weakly represented in the underlying drift. Essentially, the dither modes must be ``visible`` and ``relevant`` to the underlying drift to enable any improvement. Useful dithers must introduce variations that help the reference basis represent the science speckle field. The measured gains alone do not establish whether the less effective modal families produce weak intensity responses or introduce variations that poorly represent the science-reference mismatch.

Amplitude also acts as a control parameter. In the grouped single mode and compact strategies, gains obtained with the smaller tested amplitudes often remain close to 1 compared to other dither amplitudes. This suggests that very small perturbations do not consistently introduce enough diversity for the reference library to better represent the speckle variations present in the science data. For the modal families that benefit from HOD, amplitudes of the same order as the imposed drift generally yield the strongest gains, although the preferred values remains mode-dependent and we did not perform repeated runs to determine the exact values. This suggests that even for useful modal families, the dither must reach a sufficient scale to introduce measurable intensity variations. If the perturbation is too small, the induced speckle changes are difficult to distinguish from the noise floor, and the added reference states do not substantially improve the subtraction. In other words, the amplitude sets the strength of the perturbation, while the modal family determines its usefulness. 

Finally, comparison of grouped single mode, compact and extended libraries shows that richer libraries are only beneficial when they add diversity that improves the representation of speckle variations present in the science data. The grouped single mode libraries provide a controlled but limited sampling of the modal space. The compact linear combinations increase that diversity within a restricted family and can substantially improve performance in favourable cases. The extended set broadens the sampling further and reaches the highest peak gain among the radial-group libraries, but still does not improve all families equally. Taken together, these results suggest that HOD does not benefit simply from increasing amplitude or library size independently. This is consistent with improved performance when the selected modal family is well matched to the observed speckle variations, the dither amplitude is large enough to produce a measurable perturbation, and the reference library is constructed so that this diversity is efficiently represented in the KLIP basis. These coupled dependencies provide a compact framework for comparing dithering strategies without relying on a predictive mapping between modal order and focal-plane location. 

These trends were measured using a single imposed slew realisation of 2~nm RMS distributed across 25 modes, together with natural drift. The modal content of the imposed offset may influence which dither configurations are beneficial, but our experiments do not isolate its contribution to the separation dependence of the gains.

\subsection{Practical implementation of the dithering strategy in Roman}
\label{sec:roman_implementation} 
For Roman CGI, a practical HOD strategy must balance three coupled quantities: the number of applied DM configurations, the number of frames per configuration, and the resulting diversity of the reference library. Although the experiments were carried out on HiCAT rather than on a full Roman optical model, they nevertheless provide a useful framework for assessing how such a strategy could be incorporated into a Roman OS. 

In an operational setting, the objective would not be to lengthen the reference sequence indefinitely by adding many dither states. Rather, for a fixed reference time budget, the available integrations could be redistributed across a small number of carefully chosen DM configurations. The reference sequence would then become more diverse rather than longer. In that sense, high order dithering plays a role analogous to JWST small grid dithering, except that the diversity is introduced in a modal basis through the DMs rather than through tip and tilt offsets.

The main trade off is between diversity and per state signal to noise ratio (S/N).  Dividing a fixed reference budget across too many dither states reduces the integration obtained for each state and can cause the dither induced speckle variations to fall below the photon noise floor. In that regime, the additional reference states may provide limited improvement in the representation of the science speckle field, and the benefit for PSF subtraction becomes limited. A practical implementation therefore requires a minimum integration per dither state so that the controlled intensity modulation remains measurable. 

A second constraint is the limited number of DM configurations that can be stored and executed within the OS. Under a conservative operational scenario in which only a small number of absolute and relative DM settings are available, strategies that rely on many radial groups or on large probe sets would become impractical. A candidate implementation would use a compact set of patterns chosen to maximise reference diversity with very few states, for example one well performing grouped single mode and one additional mixed mode pattern that broadens the sampled subspace.

Within such a compact implementation, the key optimisation problem is not the total number of dithers, but the selection of their modal content and amplitudes. Our experimental results show that measurable gains can already be obtained for a limited set of radial groups, with the preferred amplitude depending on the observation configuration. In particular, the most promising gains are obtained for the \(Z_{16}\) to \(Z_{21} \) group, and more broadly for the mid-order groups when used in linear combination strategies, whereas \(Z_{22}\) to \(Z_{24}\) group benefits less from the broader libraries. This motivates testing compact sets of dither states in Roman-specific simulations to optimise PSF diversity within available DM configuration slots.

HOD is operationally attractive because it modifies only the reference acquisition, leaving the science sequence unchanged. The number of dither states, their amplitudes and their allocation within the Roman observing sequence will depend on mission-level constraints, including available slots for storing DM configurations and CGI wavefront stability during observation. These parameters should therefore be optimised using dedicated Roman simulations and on-sky measurements to diagnose the wavefront drifts. Without these, it remains difficult to determine the optimal number of dither states or quantify how redistributing the reference integration across dither patterns would affect the observing efficiency. The results indicate that a compact DM-based dithering sequence is a physically plausible route to improving RDI performance in Roman CGI.

\section{Conclusion and Perspectives}
\label{sec:conclusion}
We investigated a new observing strategy for space coronagraphs in which high-order dithering (HOD) is applied during reference star acquisition to improve post-processed detection limits. We tested whether controlled modal perturbations, introduced only during reference acquisition, can enrich the speckle diversity available to PCA-based post-processing and improve detectability in regimes relevant to the Roman Coronagraphic Instrument (CGI).

We carried out controlled experiments on the HiCAT high-contrast imaging testbed, exploring four dithering strategies: single-mode dithers over the full modal set, grouped single mode dithers by radial degree, compact and extended linear combinations by radial degree. These libraries were used to construct empirical PSF models with KLIP, and their performance was evaluated through throughput-corrected \(5\sigma\) contrast. 

Our measurements show that HOD can improve post-processed contrast limits, consistent with suitable modal content and dither amplitudes introducing speckle variations that help the reference library represent the science-reference mismatch. In the radial-group experiments, several favourable configurations use dither amplitudes of the same order as the imposed offset, although the preferred amplitude depends on the modal group. The full-modal-set single-mode libraries yield mean gains of 1.46--2.96 across the DZ and peak gains of approximately 5 relative to their zero-dither baselines. The full library samples at three times the cadence of its zero-dither subsets, so the measured gains include differences in temporal sampling as well as dither diversity. Among the grouped single-mode libraries, the \(Z_{16}\) to \(Z_{21}\) group performs best, reaching a mean gain of \(G = 1.46\) across the DZ and a peak gain of \(G_{\max} = 2.07\). Linear combinations further enrich speckle diversity in the reference library, with the extended sets reaching the highest peak gain among the radial-group libraries, \(G_{\max} = 2.51\), or about 1 mag deeper detection limits at fixed separation. The strongest gains typically occur at \(7\) to \(8\,\lambda/D\), while very small amplitudes and the \(Z_{22}\) to \(Z_{24}\) group provide limited improvement.

For the radial-group libraries, the observed peak gain of \(2.5\) at \(7\)--\(8\,\lambda/D\) would deepen a hypothetical baseline \(5\sigma\) contrast limit from \(10^{-8}\) to a few \(\times 10^{-9}\). This illustrates how HOD can improve detection limits in favourable cases. Because dithers are applied only during reference star observations, these improvements do not require additional science exposure time, although the reference strategy may still need re-optimisation.

A key limitation for implementing HOD on Roman CGI is the number of available DM configuration slots. In a conservative operational scenario, the reference library would be limited to a few distinct dithers. Strategies requiring many probes would therefore be infeasible, making careful selection of modes that maximise speckle diversity and subtraction efficiency essential. For the radial orders explored in this study, both the available DM configurations and the allocation of reference integration constrain the observing strategy. Because HOD modifies only the reference acquisition, it could be incorporated into the Roman observing sequence, subject to these constraints.

Our experiments do not provide an end-to-end prediction for Roman. HiCAT and Roman differ in pupil geometry, coronagraph design and wavefront drift environment, so dedicated Roman simulations and on-sky measurements are needed to determine the optimal number of dither states, their amplitudes and the allocation of reference time. The HiCAT results should instead be interpreted as identifying promising modal families and amplitude regimes for testing in Roman-specific simulations \cite{altinier_inprep}, rather than prescribing a final observing configuration. We deliberately operated HiCAT at reduced contrast performance to represent the CGI requirement level of $\sim10^{-7}$. Studying HOD at HiCAT's standard contrast level of $\sim10^{-8}$ remains future work, as performance estimates suggest Roman CGI may achieve contrasts better than its requirement.

Looking towards future missions such as the Habitable Worlds Observatory, HOD provides a framework for enriching empirical PSF libraries and improving post-processing where residual speckle evolution limits detectability. Future work will refine the strategy by determining optimal dither amplitudes for each mode family from throughput-corrected contrast curves and using end-to-end Roman simulations to identify which modal families best enhance CGI performance. We will also quantify how redistributing reference integration time across dither states affects detection limits and explore alternative dithering patterns and basis constructions through further testbed experiments. HOD therefore offers a promising route to improving empirical speckle modelling in space-based coronagraphy and enhancing the scientific return of future exoplanet imaging missions.

\begin{acknowledgements}
This research made use of Python and the open-source packages \texttt{NumPy}, \texttt{Matplotlib}, \texttt{Astropy}, and \texttt{HCIPy} \citep{numpy,Hunter:2007,astropy:2013,astropy:2018,astropy:2022,por2018hcipy}. This project is funded by the European Union (ERC, ESCAPE, project No. 101044152). Views and opinions expressed are, however, those of the author(s) only and do not necessarily reflect those of the European Union or the European Research Council Executive Agency. Neither the European Union nor the granting authority can be held responsible for them. We thank Nicol\'{a}s Godoy for valuable discussions and feedback on this work. S.S. acknowledges support from an STScI Postdoctoral Fellowship. 

\end{acknowledgements}
\bibliographystyle{aa} 
\bibliography{ref} 

\appendix
\onecolumn
\section{Throughput-corrected $5\sigma$ contrast for multiple Zernike mode groups}

\begin{figure*}[!h]
    \centering
    \includegraphics[width=.8\textwidth]{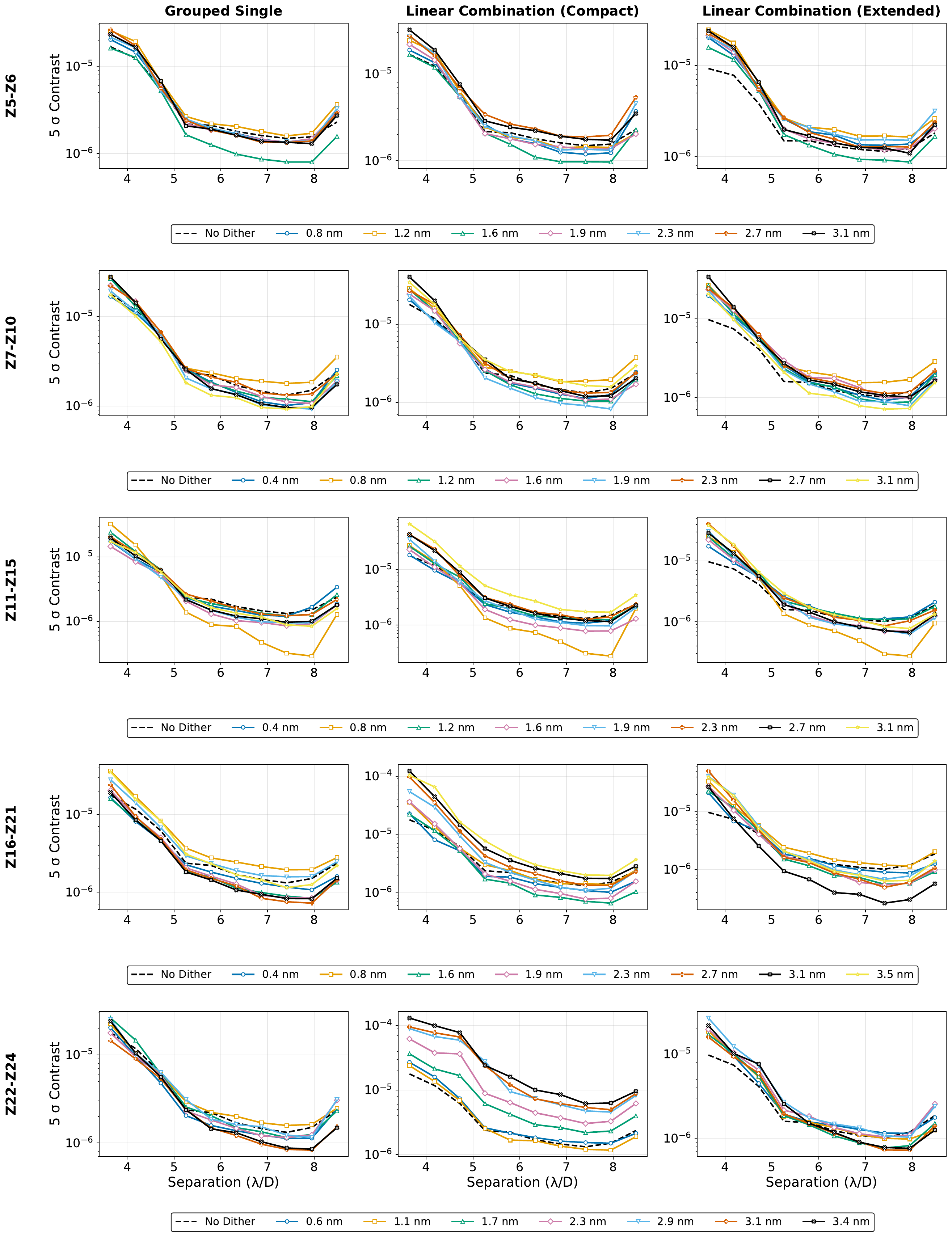}
    \caption{Throughput-corrected $5\sigma$ contrast as a function of separation $(\lambda/D)$ for multiple Zernike mode groups and configurations. Columns correspond to different reference library constructions: Grouped Single, Linear Combination (Compact), and Linear Combination (Extended). Rows show results for different Zernike mode groups: $Z_5$–$Z_6$, $Z_7$–$Z_{10}$, $Z_{11}$–$Z_{15}$, $Z_{16}$–$Z_{21}$, and $Z_{22}$–$Z_{24}$. Coloured curves indicate different probe RMS amplitudes, as listed in the legends. The dashed black curve shows the calibrated no-dither reference for each mode group, enabling direct comparison between dithered and un-dithered reference libraries.}
    \label{fig:5-sigma-contrast_curve} 
\end{figure*}

\appendix

\end{document}